\documentclass[conference,10pt,twoside,twocolumn]{IEEEtran}
\IEEEoverridecommandlockouts
\usepackage{amsmath,amssymb,amsthm,bm,mathtools}

\usepackage{algorithm}
\usepackage{algorithmic}
\usepackage{amsfonts}
\usepackage{graphicx}
\usepackage{epstopdf}
\usepackage{subfigure} 
\usepackage{color}
\usepackage{bm}
\usepackage{url}
\usepackage{booktabs}
\usepackage{tabularx}
\usepackage{stfloats}
\usepackage{microtype}
\usepackage{mathrsfs} 

\usepackage{balance}
\usepackage{microtype}
\usepackage{cite}

\ifCLASSINFOpdf
\else
   \usepackage[dvips]{graphicx}
\fi

\usepackage{xcolor}

\begin{document}
\title{Diffusion-Enhanced Joint Channel Estimation and Data Detection for Asynchronous Cell-Free Massive MIMO Systems}
\author{\IEEEauthorblockN{Gangle~Sun\textsuperscript{1}, Xiayang~Chen\textsuperscript{2,3}, Yuqi~Chen\textsuperscript{1}, Xinrui~Li\textsuperscript{1}, Ruoguang~Li\textsuperscript{1}, Wenjin Wang\textsuperscript{4}, 
Guangjie Han\textsuperscript{1}, Shi~Jin\textsuperscript{4}}\\
	\textit{\textsuperscript{1}College of Information Science and Engineering, Hohai University, Changzhou, China}\\
	\textit{\textsuperscript{2}Department of Electronic Engineering, Tsinghua University, Beijing, China}\\
    \textit{\textsuperscript{3}Chien-Shiung Wu College, Southeast University, Nanjing, China}\\
	\textit{\textsuperscript{4}National Mobile Communications Research Laboratory, Southeast University, Nanjing, China}\\
	\textit{email: sungangle@hhu.edu.cn; chenxiayang26@mails.tsinghua.edu.cn; chenyuqi@hhu.edu.cn;}\\
  \textit{xinrui\_li@hhu.edu.cn; ruoguangli@hhu.edu.cn; wangwj@seu.edu.cn; hanguangjie@gmail.com; jinshi@seu.edu.cn.}

\thanks{
Gangle Sun and Xiayang~Chen contributed equally to this work.
This work was supported in part by the National Natural Science Foundation of China (NSFC) under Grants 62601272 and 62601270, and in part by the Fundamental Research Funds for the Central Universities under Grants B260201030 and B260201027. The work of Wenjin Wang was supported by NSFC under Grant 62371122.}
}
\maketitle
\begin{abstract}
Cell-free massive multiple-input multiple-output (CF-mMIMO) is a promising architecture for future wireless networks, offering improved spectral efficiency through distributed access point (AP) cooperation. 
However, asynchronous propagation across geographically distributed APs makes reliable uplink reception challenging. 
This paper investigates joint channel estimation  and data detection (JCD) for asynchronous CF-mMIMO systems. 
By exploiting delay--angle domain sparsity, we develop a diffusion-enhanced JCD receiver framework that combines model-driven analytic priors with data-driven diffusion priors to exploit explicit channel sparsity and learned channel statistics.
For efficient implementation, the resulting iterative JCD receiver is unfolded into a trainable architecture with layer-wise adaptive prior fusion. 
Simulation results show that the proposed receiver outperforms representative baselines in both channel estimation and data detection.
\end{abstract}


\section{Introduction}\label{sec:introduction}

Cell-free massive multiple-input multiple-output (CF-mMIMO) has emerged as a promising architecture for future wireless networks, owing to its ability to improve spectral efficiency by coordinating geographically distributed access points (APs)~\cite{Elhoushy2022Cell,Ammar2022User}. 
However, the distributed AP deployment also introduces inherent synchronization challenges. 
In uplink transmission, AP-dependent propagation delays induce timing offsets across distributed APs~\cite{sun2025asynchronous}, which produce heterogeneous delay-dependent channel responses across distributed APs and significantly complicate reliable channel estimation (CE) and data detection (DD). 
Therefore, efficient CE and DD receivers under asynchronous CF-mMIMO are essential for robust uplink reception.

\subsection{Related Work}

Recently, uplink inference in CF-mMIMO systems has attracted extensive attention, especially for CE and DD. 
In particular, joint CE and DD (JCD) methods exploit the coupling between unknown channels and transmitted data symbols to improve receiver reliability. 
To jointly recover channels and data symbols, reference~\cite{Karataev2024Bilinear} proposed a distributed semi-blind JCD receiver based on bilinear expectation propagation. 
In addition, reference~\cite{Song2022Joint} developed a forward--backward splitting (FBS)-based JCD receiver by exploiting spatial channel sparsity and the bounded structure of quadrature amplitude modulation symbols. 
To address hardware and fronthaul constraints, reference~\cite{Nassirpour2025Variational} formulated a variational Bayesian JCD framework for low-resolution quantized observations.
To further improve channel state information (CSI) refinement and data recovery, the studies in~\cite{Xiong2024Data,He2025Cell} investigated data-aided and turbo-type JCD receivers. 
For cell-free unsourced random access, the authors of~\cite{Cakmak2025Joint} extended joint inference by addressing the codeword--channel association problem through approximate message passing (AMP)-based~methods.

Besides fully coupled JCD receivers, partially separated designs have also been developed for CF-mMIMO systems. 
For high-mobility scenarios, reference~\cite{Ling2024Uplink} proposed a two-stage scheme that combines CE with inter-carrier-interference cancellation. 
Under imperfect CSI, reference~\cite{Zhang2022Cloud} studied low-complexity DD for cloud radio access networks. 
To address privacy and fronthaul concerns, references~\cite{Xu2021Privacy,Xu2025Efficient} investigated privacy-preserving and federated CE methods. 
For millimeter-wave and integrated sensing and communication-oriented CF-mMIMO systems, learning-based channel estimators were further developed in~\cite{Jin2019Channel,Liu2026Cell}. 
In massive connectivity scenarios, references~\cite{Guo2022Joint,Wang2022Two,Hu2024Active,Zhao2025Joint,Dang2024Joint,Jiang2023EM,Rajoriya2024A} studied joint activity detection and channel estimation by exploiting sparse Bayesian inference, AMP-type algorithms, location-aided priors, angular-domain sparsity, asynchronous modeling, and deep unfolding.

\subsection{Contributions}


Unlike existing JCD receivers that typically assume synchronized observations or rely solely on analytical channel priors, this work considers AP-dependent timing offsets and combines sparse modeling with a learned channel prior. Specifically, we formulate asynchronous JCD through link-dependent delay responses, develop a hybrid prior that integrates delay--angle sparsity with a diffusion score, and unfold the resulting updates into a trainable architecture with layer-wise adaptive parameters. The shared score network is evaluated once per layer without iterative diffusion sampling during online reception.

\section{System Model and Problem Formulation}\label{sec:system-model}

\begin{figure}[!t]
  \centering
  \includegraphics[width=0.49\textwidth]{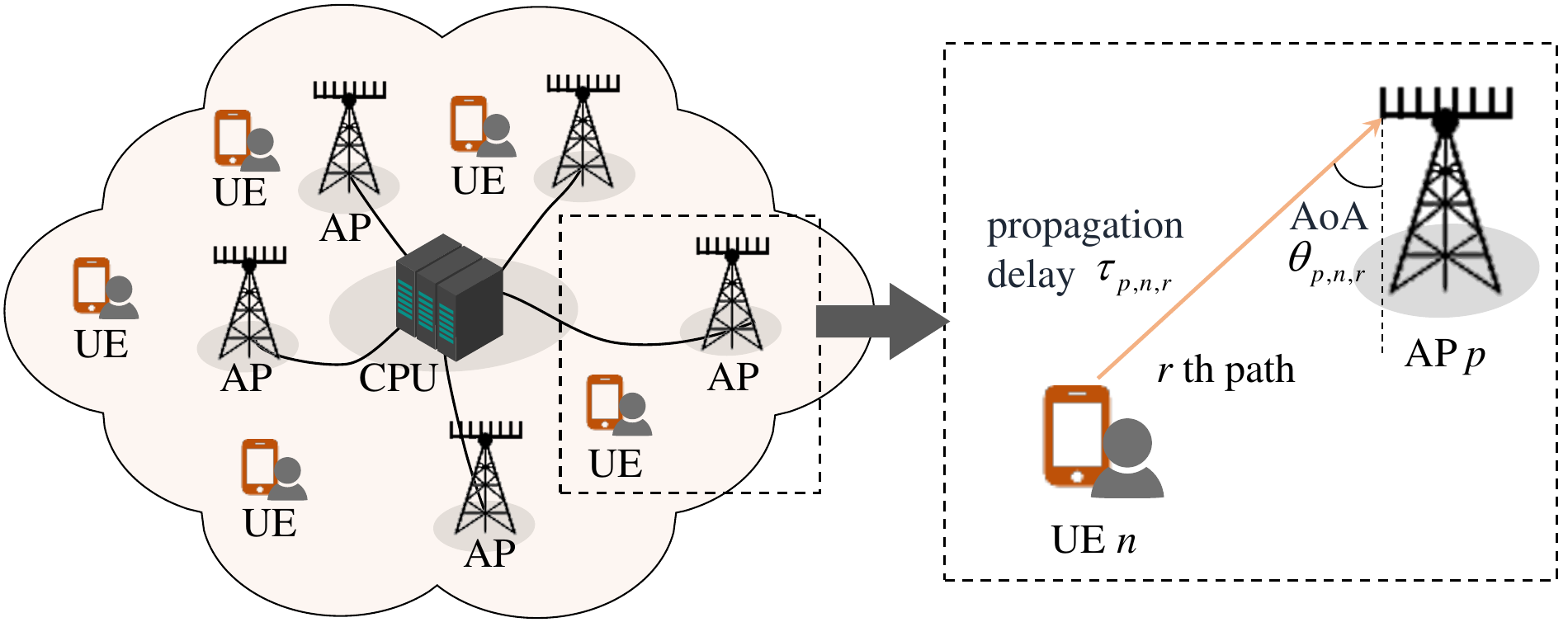}
  \caption{Illustration of the considered CF-mMIMO system, where distributed APs connected to a central processing unit (CPU) serve multiple UEs.}
  \label{fig:cell-free}
\end{figure}

As illustrated in Fig.~\ref{fig:cell-free}, we consider the uplink of a CF-mMIMO system with $P$ APs and $N$ single-antenna user equipments (UEs), where each AP is equipped with $M$ antennas. 
An orthogonal frequency-division multiple access (OFDMA) scheme is adopted, and we focus on the shared subcarrier set $\mathcal{S}=\{s_1,\ldots,s_S\}$ used by all UEs. 
The considered orthogonal frequency-division multiplexing (OFDM) symbols are indexed by $t\in\mathcal{T}=\{1,\ldots,T\}$, where $\mathcal{T}_{\mathrm p}$ and $\mathcal{T}_{\mathrm d}$ denote the pilot and data symbol sets, respectively, with $\mathcal{T}_{\mathrm p}\cup\mathcal{T}_{\mathrm d}=\mathcal{T}$ and $\mathcal{T}_{\mathrm p}\cap\mathcal{T}_{\mathrm d}=\emptyset$.

\vspace{-1mm}
\subsection{System Model}

For UE $n$, the transmitted symbol on subcarrier $s$ and OFDM symbol $t$ is denoted by $x_n^{s,t}$, where $x_n^{s,t}=p_n^{s,t}$ for $t\in\mathcal{T}_{\mathrm p}$ and $x_n^{s,t}=d_n^{s,t}$ for $t\in\mathcal{T}_{\mathrm d}$. 
Here, $p_n^{s,t}$ is the pilot symbol, and $d_n^{s,t}\in\mathcal{C}$ is the data symbol drawn from the quadrature phase-shift keying (QPSK) constellation
$\mathcal{C}\triangleq\{(\pm1\pm j)/\sqrt{2}\}$. 
Assuming block fading over the considered OFDM symbols, the received signal at AP $p$ on subcarrier $s$ and OFDM symbol $t$ can be expressed as
\begin{equation}
\textstyle\mathbf{y}_p^{s,t}
=
\sum_{n=1}^{N}
\mathbf{h}_{p,n}^{s}x_n^{s,t}
+\mathbf{w}_p^{s,t}\in\mathbb{C}^M,
\quad s\in\mathcal{S},~t\in\mathcal{T},
\end{equation}
where $\mathbf{h}_{p,n}^{s}\in\mathbb{C}^{M}$ is the channel vector from UE $n$ to AP $p$ on subcarrier $s$, and $\mathbf{w}_p^{s,t}\sim\mathcal{CN}(\mathbf{0},\sigma_w^2\mathbf{I}_M)$ is the additive receiver noise. 
Although no explicit time-shift operator appears in the frequency-domain received-signal model, the AP-dependent timing offsets are included in $\mathbf{h}_{p,n}^{s}$ through the link-specific delay-induced phase rotations, as detailed below.
Define
$\mathbf{Y}_p^{t}\triangleq\left[\mathbf{y}_p^{s_1,t},\ldots,\mathbf{y}_p^{s_S,t}\right]\in\mathbb{C}^{M\times S}$,
$\mathbf{H}_{p,n}\triangleq\left[\mathbf{h}_{p,n}^{s_1},\ldots,\mathbf{h}_{p,n}^{s_S}\right]\in\mathbb{C}^{M\times S}$,
$\boldsymbol{\Xi}_n^{t}\triangleq\operatorname{Diag}\{x_n^{s_1,t},\ldots,x_n^{s_S,t}\}\in\mathbb{C}^{S\times S}$, and
$\mathbf{W}_p^{t}\triangleq\left[\mathbf{w}_p^{s_1,t},\ldots,\mathbf{w}_p^{s_S,t}\right]\in\mathbb{C}^{M\times S}$. 
Then, the received signal over all allocated subcarriers can be written as
\begin{equation}
\textstyle\mathbf{Y}_p^{t}
=
\sum_{n=1}^{N}
\mathbf{H}_{p,n}\boldsymbol{\Xi}_n^{t}
+\mathbf{W}_p^{t}.
\label{eq:signal_model}
\end{equation}

For the link from UE $n$ to AP $p$, we assume $R_{p,n}$ dominant propagation paths. 
The $r$-th path is characterized by the equivalent complex gain $\alpha_{p,n,r}$, propagation delay $\tau_{p,n,r}$, and angle of arrival (AoA) $\theta_{p,n,r}$. 
We assume far-field propagation and a narrowband array response within each half-wavelength-spaced uniform linear array, and the channel matrix over the shared subcarriers is modeled as
\begin{equation}
\textstyle\mathbf{H}_{p,n}
=
\sum_{r=1}^{R_{p,n}}
\alpha_{p,n,r}
\mathbf{a}(\theta_{p,n,r})
\mathbf{b}(\tau_{p,n,r})^{\mathsf T},
\end{equation}
where the antenna steering vector $\mathbf{a}(\theta)$ and delay steering vector $\mathbf{b}(\tau)$ are given by
\begin{align}
\mathbf{a}(\theta)
&\triangleq\textstyle
\frac{1}{\sqrt{M}}
[
1,
e^{-j\pi\sin\theta},
\ldots,
e^{-j\pi(M-1)\sin\theta}
]^{\mathsf T}\in\mathbb{C}^{M},\\
\mathbf{b}(\tau)
&\triangleq \textstyle\frac{1}{\sqrt{S}}
[
e^{-j2\pi s_1\Delta f\tau},
\ldots,
e^{-j2\pi s_S\Delta f\tau}
]^{\mathsf T}\in\mathbb{C}^{S},
\end{align}
with $\Delta f$ denoting the subcarrier spacing.
We assume that all effective delays are within the cyclic prefix, i.e.,
$\max_{p,n,r}\tau_{p,n,r}<T_{\rm CP}$. Therefore, after cyclic-prefix removal and the discrete Fourier transform (DFT), the timing offsets appear as the subcarrier-dependent phase rotations in $\mathbf{b}(\tau_{p,n,r})$, without introducing intersymbol interference.

To exploit the structured sparsity of cell-free channels, we discretize the delay--angle domain into delay grids $\{\tau_q\}_{q=1}^{L_\tau}$ and AoA grids $\{\theta_g\}_{g=1}^{L_\theta}$, where $L_\tau=S$ and $L_\theta=M$ in this work. 
Define the dictionaries $\mathbf{D}_{\mathrm{ant}}
\triangleq
[
\mathbf{a}(\theta_1),
\ldots,
\mathbf{a}(\theta_{L_\theta})
]$ and $\mathbf{D}_{\mathrm{freq}}
\triangleq
[
\mathbf{b}(\tau_1),
\ldots,
\mathbf{b}(\tau_{L_\tau})
]^{\mathsf T}$.
Then, the channel matrix admits the representation
\begin{equation}
\mathbf{H}_{p,n}
=
\mathbf{D}_{\mathrm{ant}}
\mathbf{Z}_{p,n}
\mathbf{D}_{\mathrm{freq}},
\label{eq:angle_delay}
\end{equation}
where $\mathbf{Z}_{p,n}\in\mathbb{C}^{M\times S}$ denotes the delay--angle domain channel matrix. 
Off-grid propagation parameters spread path energy across dictionary coefficients, so the resulting representation is generally approximately sparse.
Substituting \eqref{eq:angle_delay} into \eqref{eq:signal_model} yields
\begin{equation}
\textstyle\mathbf{Y}_{p}^{t}
=
\sum_{n=1}^{N}
\mathbf{D}_{\mathrm{ant}}
\mathbf{Z}_{p,n}
\mathbf{D}_{\mathrm{freq}}
\boldsymbol{\Xi}_n^{t}
+
\mathbf{W}_{p}^{t}.
\label{eq:received_delay_angle}
\end{equation}

\subsection{Problem Formulation With Hybrid Priors}\label{sec:problem-formulation}

Based on the delay--angle domain representation, we formulate JCD as a maximum a posteriori (MAP) estimation problem. 
Let $\mathbf{Z}\triangleq[\mathbf{Z}_{p,n}]_{p,n}$ collect all delay--angle domain channels, $\mathbf{U}\triangleq[d_n^{s,t}]_{n,(s,t)\in\mathcal{S}\times\mathcal{T}_{\mathrm d}}$ collect all unknown data symbols, and $\mathbf{Y}\triangleq[\mathbf{Y}_p^t]_{p,t}$ collect all received signals. 
Assuming independent channel and symbol priors, the joint MAP estimator can be expressed as
\begin{equation}
\{\widehat{\mathbf{Z}},\widehat{\mathbf{U}}\}
=
\arg\!\!\!\!\!\!\!\!\min_{\substack{
\mathbf{Z}\in\mathbb{C}^{PM\times NS}\\ 
\mathbf{U}\in\mathcal{C}^{N\times S|\mathcal{T}_{\mathrm d}|}}}
\!\!\!\!\!\!\!\!\!\!-\log p(\mathbf{Y}\mid\mathbf{Z},\mathbf{U})
-\log p(\mathbf{Z})
-\log p(\mathbf{U}).
\end{equation}

Under the Gaussian noise model, the negative log-likelihood reduces, up to an additive constant, to the data-fidelity term
\begin{equation}
\!\!\!\!\mathcal{L}(\mathbf{Z},\mathbf{U})
\!\triangleq\!
\frac{1}{\sigma_w^2}
\sum_{p=1}^P\sum_{t=1}^T
\left\|
\mathbf{Y}_{p}^{t}
\!-\!
\sum_{n=1}^{N}
\mathbf{D}_{\mathrm{ant}}\mathbf{Z}_{p,n}
\mathbf{D}_{\mathrm{freq}}\boldsymbol{\Xi}_n^{t}
\right\|_F^2 \!\!.
\end{equation}

For the channel prior, besides the analytic sparsity-promoting priors adopted in~\cite{Sun2025deep}, we further introduce learned diffusion priors to bridge the gap between tractable analytical models and practical channel characteristics.
The analytic sparsity prior is imposed through $\mathcal{R}_{\ell_1}(\mathbf{Z})\triangleq\sum_{p=1}^{P}\sum_{n=1}^{N}\|\mathbf{Z}_{p,n}\|_1$, where $\|\cdot\|_1$ denotes the entrywise $\ell_1$ norm.
To capture implicit channel characteristics beyond explicit analytical modeling, we denote $p_{\sigma}(\mathbf Z)$ as the Gaussian-smoothed channel distribution and define $\varphi_{\sigma}(\mathbf Z)=-\log p_{\sigma}(\mathbf Z)$. The diffusion score network approximates the corresponding score, yielding
\begin{equation}
\nabla_{\mathbf Z_{p,n}^{*}}\varphi_{\sigma}(\mathbf Z)
\approx
-\mathbf S_{\theta,p,n}(\mathbf Z;\sigma).
\end{equation}
Then, the hybrid channel prior can be modeled as
\begin{equation}
p(\mathbf{Z})
\propto
\exp\!\left(
-\alpha\mathcal{R}_{\ell_1}(\mathbf{Z})
-\beta\varphi_{\sigma}(\mathbf{Z})
\right),
\end{equation}
where $\alpha,\beta\ge0$ control the strengths of the analytic sparsity prior and the learned diffusion prior, respectively. Jointly tuning $\alpha$ and $\beta$ balances analytical regularization and learned prior information, allowing explicit sparsity and learned channel statistics to be jointly exploited.

Since direct optimization over the discrete constellation is combinatorial, we relax $\mathcal{C}$ to its convex hull $\mathcal{B}=\operatorname{conv}(\mathcal{C})$, i.e.,
\begin{equation}
\textstyle\mathcal{B}
=
\left\{
z\in\mathbb{C}:
|\Re\{z\}|\le\frac{1}{\sqrt{2}},
~
|\Im\{z\}|\le\frac{1}{\sqrt{2}}
\right\},
\end{equation}
and define $\bar{\mathcal{B}}\triangleq\mathcal{B}^{N\times S|\mathcal{T}_{\mathrm d}|}$. 
To preserve the attraction to discrete constellation points, we adopt the posterior-mean-estimator (PME)-based penalty
\begin{align}
\Phi_\nu(\mathbf{U})
&\textstyle\triangleq
\sum_{n=1}^{N}
\sum_{t\in\mathcal{T}_{\mathrm d}}
\sum_{s\in\mathcal{S}}
\phi_{\nu,n}(d_n^{s,t}),\\
\phi_{\nu,n}(z)
&\textstyle\triangleq
-\nu^2\log
\sum_{c\in\mathcal{C}}
\exp\!\big(-\frac{|z-c|^2}{\nu^2}\big),
\end{align}
where $\nu>0$ controls the smoothing, with smaller $\nu$ yielding a closer approximation to the squared distance to the nearest constellation point.

Combining the likelihood, hybrid channel priors, and relaxed symbol priors, we obtain the following optimization problem:
\begin{equation}
\begin{aligned}
\min_{\mathbf{Z},\mathbf{U}}\quad
&\mathcal{L}(\mathbf{Z},\mathbf{U})
+\alpha\mathcal{R}_{\ell_1}(\mathbf{Z})
+\beta\varphi_{\sigma}(\mathbf{Z})
+\gamma\Phi_\nu(\mathbf{U}) \\
\text{s.t.}\quad
&\mathbf{Z}\in\mathbb{C}^{PM\times NS},
\quad
\mathbf{U}\in\bar{\mathcal{B}},
\end{aligned}
\label{eq:relaxed_map}
\end{equation}
where $\gamma>0$ weights the PME-based symbol prior.

\section{Deep-Unfolded Diffusion-Enhanced Joint Channel Estimation and Data Detection Receiver}\label{sec:joint-ce-dd}

Building on the relaxed MAP formulation in \eqref{eq:relaxed_map}, we first develop a diffusion-enhanced JCD (DE-JCD) receiver based on the FBS framework, and then unfold it into a trainable deep architecture with layer-wise adaptive prior fusion.

\subsection{Diffusion-Enhanced JCD Receiver}
Define the indicator function $\iota_{\bar{\mathcal{B}}}(\mathbf{U})$ as $0$ if $\mathbf{U}\in\bar{\mathcal{B}}$ and $+\infty$ otherwise. 
Then, the relaxed MAP problem in \eqref{eq:relaxed_map} can be equivalently expressed as
\begin{equation}
\begin{aligned}
\min_{\mathbf{Z},\mathbf{U}}\quad
\Psi(\mathbf{Z},\mathbf{U})
=&~\mathcal{L}(\mathbf{Z},\mathbf{U})
+\alpha\mathcal{R}_{\ell_1}(\mathbf{Z})
+\beta\varphi_{\sigma}(\mathbf{Z}) \\
&+\gamma\Phi_{\nu}(\mathbf{U})
+\iota_{\bar{\mathcal{B}}}(\mathbf{U}).
\end{aligned}
\label{eq:de_fbs_obj}
\end{equation}

To apply FBS, we decompose \eqref{eq:de_fbs_obj} into the smooth part
\begin{equation}
\mathcal{G}(\mathbf{Z},\mathbf{U})
=
\mathcal{L}(\mathbf{Z},\mathbf{U})
+\beta\varphi_{\sigma}(\mathbf{Z})
+\gamma\Phi_{\nu}(\mathbf{U}),
\end{equation}
and the nonsmooth part
\begin{equation}
\mathcal{H}(\mathbf{Z},\mathbf{U})
=
\alpha\mathcal{R}_{\ell_1}(\mathbf{Z})
+\iota_{\bar{\mathcal{B}}}(\mathbf{U}).
\end{equation}
Thus, the data-fidelity term, diffusion prior, and PME-based symbol penalty are handled by forward gradient steps, while the delay--angle sparsity regularizer and relaxed constellation constraint are handled by backward proximal/projection steps. For clarity, $[k]$ denotes the iteration index, and indexed variables are evaluated at iteration $k$.

For the channel update, given $\mathbf{U}[k]$, the gradient of $\mathcal{G}$ with respect to $\mathbf{Z}_{p,n}^{*}$ is approximated by
\begin{equation}
\begin{aligned}
\!\!\!\!\nabla_{\mathbf{Z}_{p,n}^{*}}\mathcal{G}
\approx&\textstyle
-\frac{1}{\sigma_w^2}
\sum_{t=1}^{T}
\mathbf{D}_{\mathrm{ant}}^{\mathsf H}
\mathbf{R}_p^{t}(\mathbf{Z}[k],\mathbf{U}[k])
(\boldsymbol{\Xi}_n^{t})^{\mathsf H}
\mathbf{D}_{\mathrm{freq}}^{\mathsf H} \\
&-\beta\mathbf{S}_{\theta,p,n}(\mathbf{Z}[k];\sigma),
\end{aligned}
\label{eq:z_grad_compact}
\end{equation}
where the residual matrix is defined as
\begin{equation}
\textstyle \mathbf{R}_p^{t}(\mathbf{Z},\mathbf{U})
\triangleq
\mathbf{Y}_p^t
-
\sum_{n=1}^{N}
\mathbf{D}_{\mathrm{ant}}\mathbf{Z}_{p,n}
\mathbf{D}_{\mathrm{freq}}\boldsymbol{\Xi}_n^t .
\end{equation}
Besides, 
$\mathbf{S}_{\theta,p,n}(\mathbf{Z};\sigma)$ denotes the $(p,n)$-th block of the learned diffusion score. 
The channel forward step is then given by
\begin{equation}
\widetilde{\mathbf{Z}}_{p,n}[k]
=
\mathbf{Z}_{p,n}[k]
-
\eta_Z
\nabla_{\mathbf{Z}_{p,n}^{*}}\mathcal{G},
\quad \forall p,n,
\end{equation}
where $\eta_Z>0$ is the channel-update step size. 
The corresponding backward step is the proximal mapping of the $\ell_1$ regularizer, implemented by elementwise complex soft-thresholding:
\begin{equation}
\textstyle\mathbf Z[k+1]
=
\left(
1-\frac{\eta_Z\alpha}{2|\widetilde{\mathbf Z}[k]|}
\right)_{+}
\widetilde{\mathbf Z}[k],
\end{equation}
where $(x)_+\triangleq\max(x,0)$, and the division and absolute-value operations are applied elementwise. For any entry satisfying $|\widetilde{\mathbf{Z}}[k]|=0$, the corresponding output is defined as zero, and the division is not evaluated.
This step promotes the sparse structure of the delay--angle domain channel coefficients.

For the data update, define the per-subcarrier residual
\begin{equation}
\textstyle \mathbf{r}_p^{s,t}(\mathbf{Z},\mathbf{U})
=
\mathbf{y}_p^{s,t}
-
\sum_{n=1}^{N}
\mathbf{h}_{p,n}^{s}d_n^{s,t},
\quad s\in\mathcal{S},~t\in\mathcal{T}_{\mathrm d},
\end{equation}
where $\mathbf{h}_{p,n}^{s}$ is obtained from the current channel estimate 
$\mathbf{H}_{p,n}=\mathbf{D}_{\mathrm{ant}}\mathbf{Z}_{p,n}\mathbf{D}_{\mathrm{freq}}$. 
For each data symbol $d_n^{s,t}$, the gradient of the smooth part is
\begin{equation}
\textstyle\nabla_{(d_n^{s,t})^{*}}\mathcal{G}
=
-\frac{1}{\sigma_w^2}
\sum_{p=1}^{P}
(\mathbf{h}_{p,n}^{s})^{\mathsf H}
\mathbf{r}_p^{s,t}(\mathbf{Z},\mathbf{U})
+
\gamma\nabla_{z^{*}}\phi_{\nu,n}(d_n^{s,t}).
\end{equation}
The PME-induced gradient is given by~\cite{Zilberstein2023Annealed}
\begin{equation}
\textstyle\nabla_{z^{*}}\phi_{\nu,n}(z)
=
\sum_{c\in\mathcal{C}}\omega_{n,c}(z)(z-c),
\end{equation}
where $\omega_{n,c}(z)
=
\frac{\exp(-|z-c|^2/\nu^2)}
{\sum_{c'\in\mathcal{C}}\exp(-|z-c'|^2/\nu^2)}$.

Accordingly, the data forward step can be rewritten as 
\begin{equation}
\widetilde{d}_n^{s,t}[k]
=
d_n^{s,t}[k]
-
\eta_U
\nabla_{(d_n^{s,t})^{*}}\mathcal{G}(\mathbf{Z}[k+1],\mathbf{U}[k]),
\end{equation}
where $\eta_U>0$ is the data-update step size. 
The backward step projects the intermediate symbol onto the relaxed QPSK box:
\begin{equation}
d_n^{s,t}[k+1]
=
\operatorname{proj}_{\mathcal{B}}
\big(\widetilde{d}_n^{s,t}[k]\big).
\end{equation}
Since $\mathcal{B}$ is box-constrained, $\operatorname{proj}_{\mathcal{B}}(\cdot)$ reduces to clipping the real and imaginary parts separately to $[-1/\sqrt{2},1/\sqrt{2}]$.

\subsection{Deep-Unfolded DE-JCD Receiver}

The above diffusion-enhanced JCD iterations are unfolded into a $K$-layer trainable network, where these layers are indexed by $k=0,\ldots,K-1$. Each layer introduces six trainable scalars: two step sizes, three effective prior weights, and one constellation-smoothing parameter.

Specifically, the trainable parameter set at the $k$-th layer is
\begin{equation}
\Theta[k]=
\left\{
\eta_Z[k],\eta_U[k],
\widetilde{\alpha}[k],
\widetilde{\beta}[k],
\widetilde{\gamma}[k],
\nu[k]
\right\}.
\end{equation}
Here, $\eta_Z[k]$ and $\eta_U[k]$ are layer-wise step sizes; $\widetilde{\alpha}[k]$, $\widetilde{\beta}[k]$, and $\widetilde{\gamma}[k]$ denote the effective strengths of the sparsity prior, diffusion prior, and PME-based symbol penalty, respectively; $\nu[k]$ controls the sharpness of the constellation attraction.
The fixed weights $\alpha$, $\beta$, and $\gamma$ in \eqref{eq:relaxed_map} are absorbed into their layer-wise effective counterparts $\widetilde{\alpha}[k]$, $\widetilde{\beta}[k]$, and $\widetilde{\gamma}[k]$, respectively. 
The prescribed noise level $\sigma[k]$ remains fixed during unfolded-network training.
All parameters in $\Theta[k]$ are constrained to be positive through the softplus function and jointly learned during end-to-end training.

\begin{figure}
  \centering
  \includegraphics[width=0.49\textwidth]{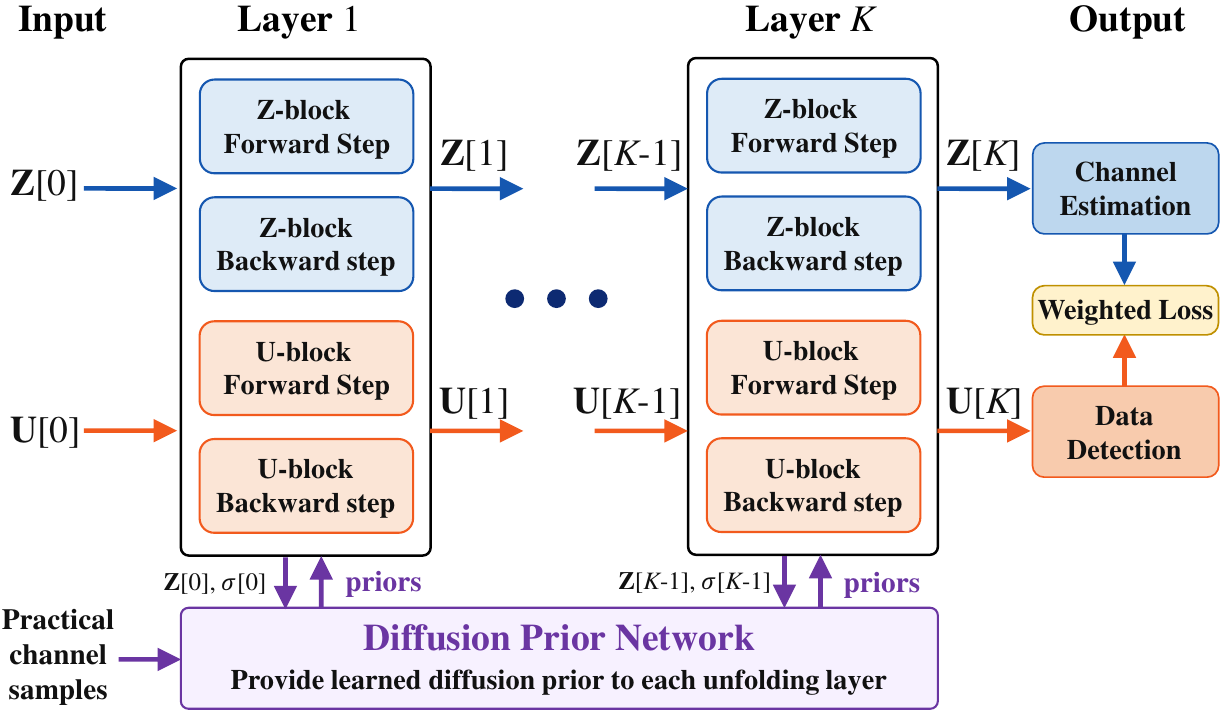}
  \caption{Architecture of the proposed DUDE-JCD receiver. Each layer contains channel-update and data-update blocks, while the diffusion-score network provides learned prior information for the channel update.}
  \label{fig:deep-unfolding}
\end{figure}

With these trainable parameters, the unfolded channel forward step becomes
\begin{equation}
\begin{aligned}
\widetilde{\mathbf{Z}}_{p,n}[k]
=&~\textstyle\mathbf{Z}_{p,n}[k]
+\frac{\eta_Z[k]}{\sigma_w^2}
\sum_{t=1}^{T}
\mathbf{D}_{\mathrm{ant}}^{\mathsf H}
\mathbf{R}_p^{t}(\mathbf{Z}[k],\mathbf{U}[k]) \\
&\times
(\boldsymbol{\Xi}_n^{t})^{\mathsf H}
\mathbf{D}_{\mathrm{freq}}^{\mathsf H}
+\widetilde{\beta}[k]
\mathbf{S}_{\theta,p,n}(\mathbf{Z}[k];\sigma[k]),
\end{aligned}
\label{eq:unfolded_z_update}
\end{equation}
followed by the layer-wise soft-thresholding operation
\begin{equation}
\textstyle\mathbf{Z}[k+1]
=
\left(1-\frac{\widetilde{\alpha}[k]}{|\widetilde{\mathbf{Z}}[k]|}\right)_{+}
\widetilde{\mathbf{Z}}[k].
\end{equation}
Similarly, the unfolded data forward step is
\begin{align}
\!\!\!\widetilde{d}_n^{s,t}[k]
=&~\textstyle d_n^{s,t}[k]
+\frac{\eta_U[k]}{\sigma_w^2}
\sum_{p=1}^{P}
(\mathbf{h}_{p,n}^{s})^{\mathsf H}
\mathbf{r}_p^{s,t}(\mathbf{Z}[k+1],\mathbf{U}[k]) \notag\\
&-\widetilde{\gamma}[k]
\nabla_{z^{*}}\phi_{\nu[k],n}
\big(d_n^{s,t}[k]\big),
\, \forall n,~s\in\mathcal{S},~t\in\mathcal{T}_{\mathrm d},
\label{eq:unfolded_u_update}
\end{align}
followed by $
  d_n^{s,t}[k+1]
=
\operatorname{proj}_{\mathcal{B}}
\big(\widetilde{d}_n^{s,t}[k]\big)$.
After $K$ unfolding layers, the final hard decision is obtained by quantizing the soft symbol estimate onto the QPSK constellation, i.e.,
\begin{equation}
\!\!\!\widehat{d}_n^{s,t}
=
\arg\min_{c\in\mathcal{C}}
\left|d_n^{s,t}[K]-c\right|^2,
\quad \forall n,~s\in\mathcal{S},~t\in\mathcal{T}_{\mathrm d}.
\end{equation}
The structure of the above deep-unfolded DE-JCD (DUDE-JCD) receiver is illustrated in Fig.~\ref{fig:deep-unfolding}.

\subsection{Network Training}

The diffusion-score network is trained offline using delay--angle domain channel samples. 
Let $\mathbf{Z}_{\mathrm{clean}}$ denote a clean channel sample drawn from the empirical training distribution. 
For a noise level $\sigma_m$ sampled from a prescribed noise schedule, a perturbed sample is generated as
\begin{equation}
\widetilde{\mathbf{Z}}
=
\mathbf{Z}_{\mathrm{clean}}
+\sigma_m\boldsymbol{\varepsilon},
\qquad
\boldsymbol{\varepsilon}\sim\mathcal{CN}(\mathbf{0},\mathbf{I}).
\end{equation}
The score network $\mathbf{S}_{\theta}(\widetilde{\mathbf{Z}};\sigma_m)$ takes the noisy delay--angle channel coefficients and the noise level as inputs, and outputs a score estimate with the same dimension as $\widetilde{\mathbf{Z}}$. 
It is trained to approximate the conjugate score of the perturbed density by minimizing the denoising score matching loss
\begin{equation}
\!\!\!\!\textstyle\min_{\theta}
\mathbb{E}_{\mathbf{Z}_{\mathrm{clean}},\sigma_m,\boldsymbol{\varepsilon}}
\left[
w(\sigma_m)
\left\|
\mathbf{S}_{\theta}(\widetilde{\mathbf{Z}};\sigma_m)
+
\frac{\widetilde{\mathbf{Z}}-\mathbf{Z}_{\mathrm{clean}}}{\sigma_m^2}
\right\|_F^2
\right],
\end{equation}
where $w(\sigma_m)>0$ is a noise-dependent weighting factor. 
After training, the learned score is incorporated into the channel forward step through $
\nabla_{\mathbf{Z}^{*}}\varphi_{\sigma}(\mathbf{Z})
\approx
-\mathbf{S}_{\theta}(\mathbf{Z};\sigma)$,
which guides the channel estimate toward delay--angle domain structures.

The unfolded receiver is then trained end-to-end using supervised channel and symbol labels. 
Given the ground-truth channel coefficients $\mathbf{Z}_{\mathrm{gt}}$ and data symbols $\mathbf{U}_{\mathrm{gt}}$, the training loss is
\begin{equation}
\begin{aligned}
\mathcal{J}
=&~\textstyle
\lambda_Z
\sum_{p=1}^{P}\sum_{n=1}^{N}
\left\|
\mathbf{Z}_{p,n}[K]
-\mathbf{Z}_{p,n,\mathrm{gt}}
\right\|_F^2 \\
&+\textstyle
\lambda_U
\sum_{n=1}^{N}
\sum_{t\in\mathcal{T}_{\mathrm d}}
\sum_{s\in\mathcal{S}}
\left|
d_n^{s,t}[K]
-d_{n,\mathrm{gt}}^{s,t}
\right|^2 ,
\end{aligned}
\end{equation}
where $\lambda_Z$ and $\lambda_U$ balance the channel-estimation and data-detection losses. 
For numerical stability, positive layer-wise parameters are parameterized by the softplus function, and a smoothed version of the soft-thresholding operator can be used during backpropagation.

\subsection{Complexity Analysis}

Let $R=PM$, $T_d=|\mathcal{T}_{\mathrm d}|$, $Q=|\mathcal C|$, and $g$ denote the base channel width of the score network. The model-driven updates in each unfolding layer require $\mathcal{O}(RNS(M+S+T)+QNST_d)$ operations, while one score-network evaluation requires $\mathcal{O}(g^2RNS)$. Hence, the dominant online complexity of the $K$-layer DUDE-JCD receiver is $
\mathcal{O}\!\left(
K[RNS(M+S+T+g^2)+QNST_d]
\right)$.
Without the diffusion prior, the $g^2RNS$ term is removed. The $2311$ noise levels are used only for offline score training and do not introduce additional online iterations.

\section{Simulation Results}

This section evaluates the proposed DUDE-JCD receiver for asynchronous CF-mMIMO systems.

\subsection{Simulation Setup}

Unless otherwise specified, we consider a CF-mMIMO system with $P=4$ APs, each equipped with $M=8$ antennas, serving $N=8$ single-antenna UEs. 
The OFDMA system uses $S=72$ shared subcarriers 
at the carrier frequency $2.6$ GHz with subcarrier spacing $\Delta f=30$ kHz. 
Each coherence block contains $T=32$ OFDM symbols, including $|\mathcal{T}_{\mathrm p}|=8$ pilot symbols and $|\mathcal{T}_{\mathrm d}|=24$ data symbols. 
The average receive signal-to-noise ratio (SNR) is varied from $0$ dB to $20$ dB and is defined as $\mathrm{SNR}
\triangleq
\frac{
\sum_{p=1}^{P}\sum_{t=1}^{T}
\left\|
\sum_{n=1}^{N}
\mathbf{H}_{p,n}\boldsymbol{\Xi}_n^{t}
\right\|_F^2
}{
PTMS\sigma_w^2
}$,
where $PTMS\sigma_w^2$ is the expected noise power over all APs, OFDM symbols, antennas, and subcarriers.

The four APs are located at $(50,50)$, $(50,-50)$, $(-50,50)$, and $(-50,-50)$ m, with antenna height $10$ m. 
The UEs are uniformly distributed in the horizontal region $[-100,100]\times[-100,100]$ m$^2$, with user height $1.5$ m. 
Cell-free channels are generated by QuaDRiGa under the 3GPP TR~38.901 UMi-LOS scenario.

\begin{figure}
  \centering
  \includegraphics[width=0.46\textwidth]{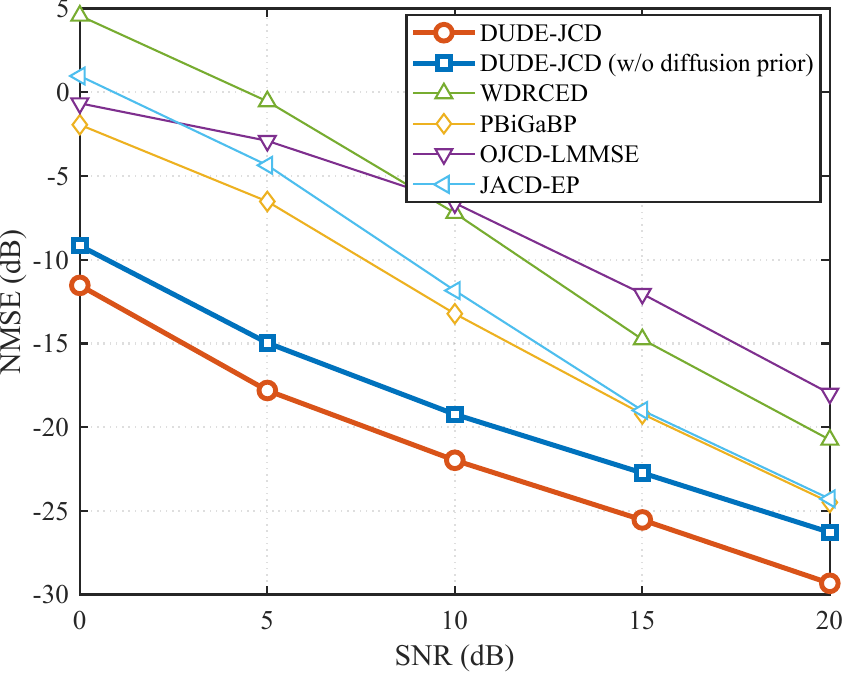}
  \caption{NMSE performance comparison under different SNR settings.}
  \label{fig:nmse}
\end{figure}

For the proposed deep-unfolded receiver, the number of unfolding layers is set to $K=12$. 
The diffusion prior is trained offline using $10^4$ delay--angle-domain channel samples. 
Following \cite{song2020improved}, we adopt a noise-conditional score network version 2 (NCSNv2) backbone with $g=32$. The real and imaginary parts of each delay--angle channel matrix are treated as two input channels. The score network is shared across all unfolding layers. The 2311 geometric noise levels, given by $\sigma_i=30\times0.995^{i-1}$ for $i=1,\ldots,2311$, are used only for offline score training and do not correspond to 2311 online inference steps.

The initial channel estimate $\mathbf{Z}[0]$ is obtained by pilot matched filtering and delay--angle transformation, and $\mathbf{U}[0]$ is initialized by the linear minimum mean-square error (LMMSE) detection. The unfolded network is trained for $100$ epochs using AdamW with $\lambda_Z=1$, $\lambda_U=2$, a learning rate of $5\times10^{-4}$, and a mini-batch size of $32$.

\subsection{Baselines and Performance Metrics}
{To evaluate the proposed receiver, we adopt several representative JCD methods, including WDRCED~\cite{Gao2025Recursive}, PBiGaBP~\cite{Rayan2025Joint}, OJCD-LMMSE~\cite{Li2025Joint}, and JACD-EP~\cite{Forsch2024Distributed}. Furthermore, to validate the effectiveness of the diffusion mechanism, we also include a DUDE-JCD variant without the diffusion prior, i.e., $\widetilde{\beta}[k]=0$ for all unfolding layers, denoted as ``DUDE-JCD (w/o diffusion prior)".} All baselines are reimplemented using the same AP-dependent delays, pilot and data resources, channel realizations, and SNR definition. In particular, JACD-EP is applied to the asynchronous frequency-domain channels generated in this work rather than directly using results from its original synchronous setting. Since all considered UEs are scheduled, its activity indicators are fixed to one.

The evaluation metrics encompass the normalized mean square error (NMSE) for CE and the symbol error rate (SER) for DD. Mathematically, the NMSE and SER are defined as
\begin{equation}
\textstyle\mathrm{NMSE}
=
\frac{\sum_{p=1}^{P}\sum_{n=1}^{N}\|\widehat{\mathbf{Z}}_{p,n}-\mathbf{Z}_{p,n}\|_F^2}
{\sum_{p=1}^{P}\sum_{n=1}^{N}\|\mathbf{Z}_{p,n}\|_F^2},
\end{equation}
\begin{equation}
\textstyle\mathrm{SER}
=
\frac{1}{N S |\mathcal{T}_{\mathrm d}|}
\sum_{n=1}^{N}\sum_{s\in\mathcal{S}}\sum_{t\in\mathcal{T}_{\mathrm d}}
\mathbb{I}\!\left(\widehat{d}_n^{s,t}\neq d_n^{s,t}\right).
\end{equation}
Here, $\mathbb{I}\{\mathcal{E}\}$ equals one if event $\mathcal{E}$ occurs and zero otherwise.

\begin{figure}
  \centering
  \includegraphics[width=0.46\textwidth]{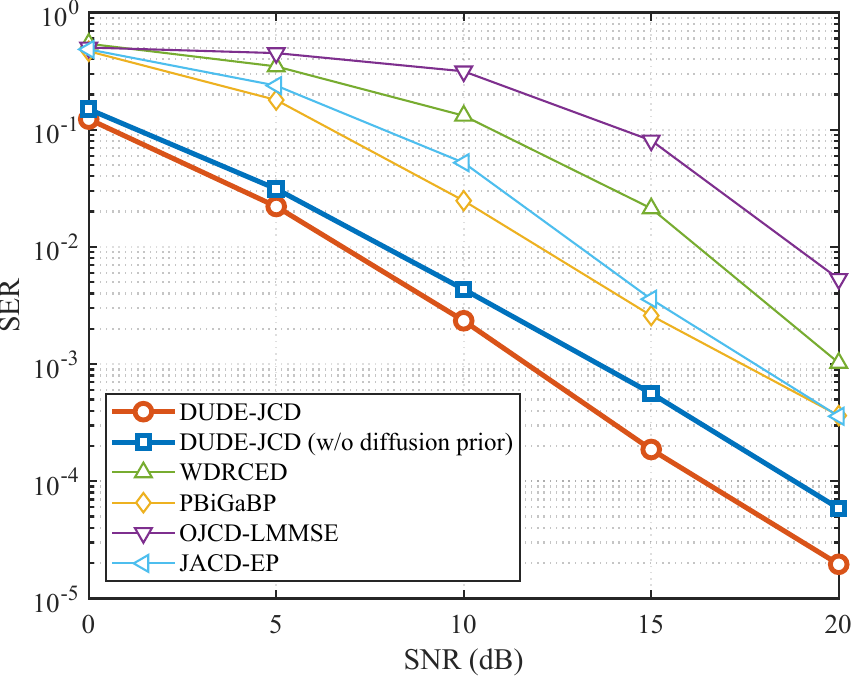}
  \caption{SER performance comparison under different SNR settings.}
  \label{fig:ser}
\end{figure}

\subsection{Result Analysis}
Figs.~\ref{fig:nmse} and~\ref{fig:ser} compare the CE and DD performance of different receivers under various SNR conditions. 
{DUDE-JCD achieves the lowest NMSE and SER among the compared receivers over the considered SNR range.} 
As shown in Fig.~\ref{fig:nmse}, DUDE-JCD yields the lowest NMSE, indicating more accurate recovery of delay--angle domain channels under asynchronous propagation in CF-mMIMO systems. 
Meanwhile, Fig.~\ref{fig:ser} shows that DUDE-JCD also attains the lowest SER. 
It is also observed that even the variant without the diffusion prior outperforms the baseline schemes, demonstrating the effectiveness of the unfolded JCD structure itself. 
These results validate the effectiveness of the proposed receiver for joint CE and DD in asynchronous CF-mMIMO systems.

The diffusion prior further reduces NMSE and SER relative to the unfolded receiver without diffusion, demonstrating the benefit of learned channel information beyond the analytic sparsity regularization.

\section{Conclusion}\label{sec:conclusion}
In this paper, we investigated JCD for asynchronous CF-mMIMO systems. 
By exploiting delay--angle domain sparsity, we formulated a hybrid-prior optimization framework that combines model-driven sparse regularization with learned diffusion priors. 
We then developed a diffusion-enhanced JCD receiver and unfolded it into a trainable architecture with layer-wise adaptive fusion. 
Simulation results verify that the proposed JCD receiver effectively integrates diffusion priors with model-driven receiver design, thereby improving the reception performance.

\ifCLASSOPTIONcaptionsoff
  \newpage
\fi

\balance
\bibliographystyle{IEEEtran}
\bibliography{./bib/Refabrv,./bib/IEEEbib1}
\balance

\end{document}